\documentclass[letterpaper]{article} % DO NOT CHANGE THIS
\usepackage{aaai2026}  % DO NOT CHANGE THIS
\usepackage{times}  % DO NOT CHANGE THIS
\usepackage{helvet}  % DO NOT CHANGE THIS
\usepackage{courier}  % DO NOT CHANGE THIS
\usepackage[hyphens]{url}  % DO NOT CHANGE THIS
\usepackage{graphicx} % DO NOT CHANGE THIS
\usepackage{natbib}  % DO NOT CHANGE THIS AND DO NOT ADD ANY OPTIONS TO IT
\usepackage{caption} % DO NOT CHANGE THIS AND DO NOT ADD ANY OPTIONS TO IT
\usepackage{algorithm}
\usepackage{algorithmic}

\usepackage{newfloat}
\usepackage{listings}
\DeclareCaptionStyle{ruled}{labelfont=normalfont,labelsep=colon,strut=off} % DO NOT CHANGE THIS
\floatstyle{ruled}
\newfloat{listing}{tb}{lst}{}
\floatname{listing}{Listing}
\title{%MADS: Multi-Agent Disaster Simulation - LLM-based Human Behavior Modeling on Physical Hazard
    RESPOND: Realistic Environment Simulation of Population and Natural Disasters with LLM-Driven Agents
}
\author{
    Roman~Sultimov, Mikhail~Mozikov, Dmitrii~Abramov, Maria~Kovalchuk,
    Maksim~Malykh, Ilya~Makarov, Andrei~Osiptsov, Aleksandr~Volkov, Yury~Maximov
}
\affiliations{}

\usepackage{bibentry}
\begin{document}

\maketitle

\begin{abstract}
Climate change is driving more frequent and severe disasters, putting people and infrastructure at risk. Protecting communities requires models that capture both natural disasters dynamics and how people behave under extreme conditions. This demo presents RESPOND, a multi-agent LLM-enhanced platform that jointly simulates natural hazards and human response. RESPOND couples high-fidelity flood AI forecasting an agent-based model of human behavior. LLM modules improve each agent decision-making, enabling context-aware reasoning over alerts, road closures, social signals, and changing water levels. The system simulates evacuation flows, resource seeking, and communication patterns producing actionable outputs for emergency management, urban planning, and policy. In the live demo one can run what-if or predicted scenarios, adjust assumptions, and observe emergent population behavior and risk hot spots in real time. By tightly coupling dynamic hazards with LLM-driven multi-agent behavior, RESPOND moves beyond fragmented tools and offers a practical, integrated platform for disaster preparedness and response.
%Climate change results in rise of natural disasters posing a substantial threat for human population. To protect people, emergency responders should well model human behavior under extreme circumstances. This paper introduces RESPOND, a multi-agent large language model (LLM)-enhanced tool that jointly simulates natural hazards and human response.  The core innovation of RESPOND lies in its seamless integration of high-fidelity flood depth maps, derived from advanced AI flood forecasting models, with complex multi-agent simulations of human behavior. LLMs are used to improve agents decision-making, enabling more realistic and accurate responses to changing flood conditions. By simulating population movements, resource allocation, and communication patterns under various flood scenarios, RESPOND provides critical insights for emergency management, urban planning, and policy development. This demonstration highlights how MADS offers a comprehensive, integrated platform for understanding and mitigating the impacts of natural disasters, moving beyond traditional siloed approaches to disaster preparedness and response.
%\par
%{\bf Simulator link:} \url{https://respondai.tech}
\end{abstract}


\section{Introduction}
The frequency and intensity of natural disasters are rising, demanding robust and adaptive  management strategies to protect people and infrastructure~\cite{alexander2018natural,krichen2024managing, Liu2024_ai_flood_management, taniushkina2024case,shevchenko2024climate}. Effective preparedness depends on accurately predicting impacts on at-risk people and realistically simulating their responses as conditions change. Yet many simulators simplify human behavior and ignore real-time environmental data, which limits their value in critical situations.

Current simulation approaches often limited as using simplified models of human behavior and lacking real-time environmental data integration, which restrict their predictive power in complex, evolving scenarios \cite{Martin2016_limits_prediction, Kattenstroth2024_digital_factory, Tornberg2025_llm_abm, Gao2024_nature_abms}.  
Multi-Agent Systems (MAS) can model complex disaster settings by representing individuals (agents) with distinct attributes, decisions, and interactions — capturing emergent behaviors like evacuation dynamics and communication under stress~\cite{dorri2018multi, Keykhaei2024_earthquake_evacuation}. Unfortunately, even advanced MAS struggle to incorporate nuanced human cognitive processes and adapt to rapidly changing environmental conditions or unstructured information inherent during disasters \cite{Xue2024_post_disaster_recovery}.  Large Language Models (LLMs) enable missing capabilities with their power in natural language understanding, generation, and complex reasoning. 

This paper presents {RESPOND}, a demo system that combines MAS, LLMs, and advanced flood forecasting to jointly simulate hazards and human response. RESPOND provides high-fidelity, near real-time flood dynamics prediction and uses LLM-driven agent cognition to produce realistic, context-aware decisions at population scale. It advances the state-of-the-art by
\begin{itemize}
    \item {\it dynamic hazard integration}, i.e. near-real-time high-fidelity forecasts of flooding dynamics; 
    \item {\it LLM-driven agent cognition} enabling interpretation of alerts, road closures, and other unstructured inputs and context-aware decision making beyond rule-based logic;
    %\item {\it population-scale response simulation} that include models for evacuation flows, resource seeking, and communication patterns across scenarios, revealing emergent behaviors for planning and policy.
    \item \textit{complex population response simulation} capturing evacuation, resource access, and communication across scenarios to inform planning and policy.
    %\item \textit{population-scale response simulation}: captures evacuation, resource access, and communication across scenarios to inform planning and policy;
\end{itemize}

%This paper introduces MADS (Multi-Agent Disaster Simulation), a novel system designed to bridge these gaps by synergistically combining multi-agent modeling with LLMs and advanced flood forecasting. MADS addresses existing limitations by:  
%\begin{enumerate}
%    \item integrating High-Fidelity Flood Depth Maps: Utilizing real-time or near real-time flood forecasting data, continuously updated by hydrological and machine learning models, to generate dynamic flood depth maps. These maps provide critical, evolving environmental input, reflecting conditions as they develop or are predicted over short time horizons.  
%    \item enhancing Agent Intelligence with LLMs: Equipping individual agents with LLM-driven cognitive modules for more realistic, adaptive, and context-aware decision-making. This moves beyond traditional rule-based systems to incorporate complex reasoning and natural language understanding in response to evolving flood conditions and information.  
%    \item simulating Complex Population Responses: Offering a comprehensive platform to simulate intricate interactions between the environment and the population, encompassing evacuation behaviors, resource seeking, and communication strategies across various flood scenarios.
%\end{enumerate}

\section{Related Work}
Research in multi-agent systems has long supported disaster management by simulating evacuation dynamics, coordination, and communication during crises~\cite{Massaguer2006_mads}. More recently, the integration of LLMs into agent-based modeling has enabled agents to reason and communicate in more human-like ways~\cite{Gao2024_nature_abms,Larooij2025_abm_problems_arxiv}. Emerging work showcases LLM-driven agents in large-scale simulations for understanding behavior and social dynamics~\cite{Piao2025_agentsociety_arxiv,Chen2025_hai_simulating_agents,Grobelnik2025_emergent_sikdd}, as well as for decision support in disaster contexts~\cite{Xu2025_ijdr_disc_mgmt,Xie2025_marsha_nature, Bao2025_flood_prediction, owen2019importance}. These systems advance realism by allowing agents to demonstrate sophisticated cognition and emergent collective behaviors~\cite{Piao2025_agentsociety_v1_arxiv,Zhang2025_social_science_arxiv}.

%MADS builds upon research in multi-agent systems (MAS) for disaster management, LLM applications in agent-based modeling, and flood forecasting. MAS have proven effective for simulating human behaviors during disasters, modeling evacuation and response coordination \cite{Massaguer2006_mads}. The integration of LLMs into MAS is a growing area, enabling more human-like reasoning and communication \cite{Gao2024_hssc_abms,Gao2024_nature_abms,Larooij2025_abm_problems_arxiv}. Recent advancements showcase LLM-driven agents in complex simulations for understanding human behaviors and societal dynamics \cite{Piao2025_agentsociety_arxiv,Wang2025_multiagents_survey_arxiv,Chen2025_hai_simulating_agents,Grobelnik2025_emergent_sikdd}, processing vast textual information for decision support in disaster contexts \cite{Xu2025_ijdr_disc_mgmt}, as seen in systems like MARSHA \cite{Xie2025_marsha_nature}. 

In parallel, natural disasters and flood forecasting models have advanced dramatically, producing high-resolution, real-time flood depth maps critical for preparedness and response~\cite{OkeukwuOgbonnaya2025_llm_surveys_arxiv,GlobalFloodDatabase2025,Delrieu2021_applsci_prob_flood}. Recent innovations include Large Multimodal Models (LMMs) for flood-depth estimation from images~\cite{Lyu2025_wrr_flood_depth,DeepFlood2025_scidata_dataset} and LLM–GIS integration for geospatial analysis~\cite{Zhu2024_ijgis_flood_llm}.

Unfortunately, a key state-of-the-art gap remains: while MAS and LLM research improves agent realism, it rarely integrates dynamic, high-fidelity hazard forecasts into simulations. Conversely,  natural disasters forecasting systems generate rich predictions but lack mechanisms to translate them into real-time, agent-level behavioral responses that capture complex human decision-making under stress~\cite{Alomari2023_ijdr_saee,Ma2025_safety_science_fire_evac}. 

RESPOND closes this gap by combining real-time flood maps with LLM-driven agents to simulate physical, social, and logistical disaster impacts in a unified testbed.

\begin{figure}[t]
    \centering
    \includegraphics[width=1\linewidth]{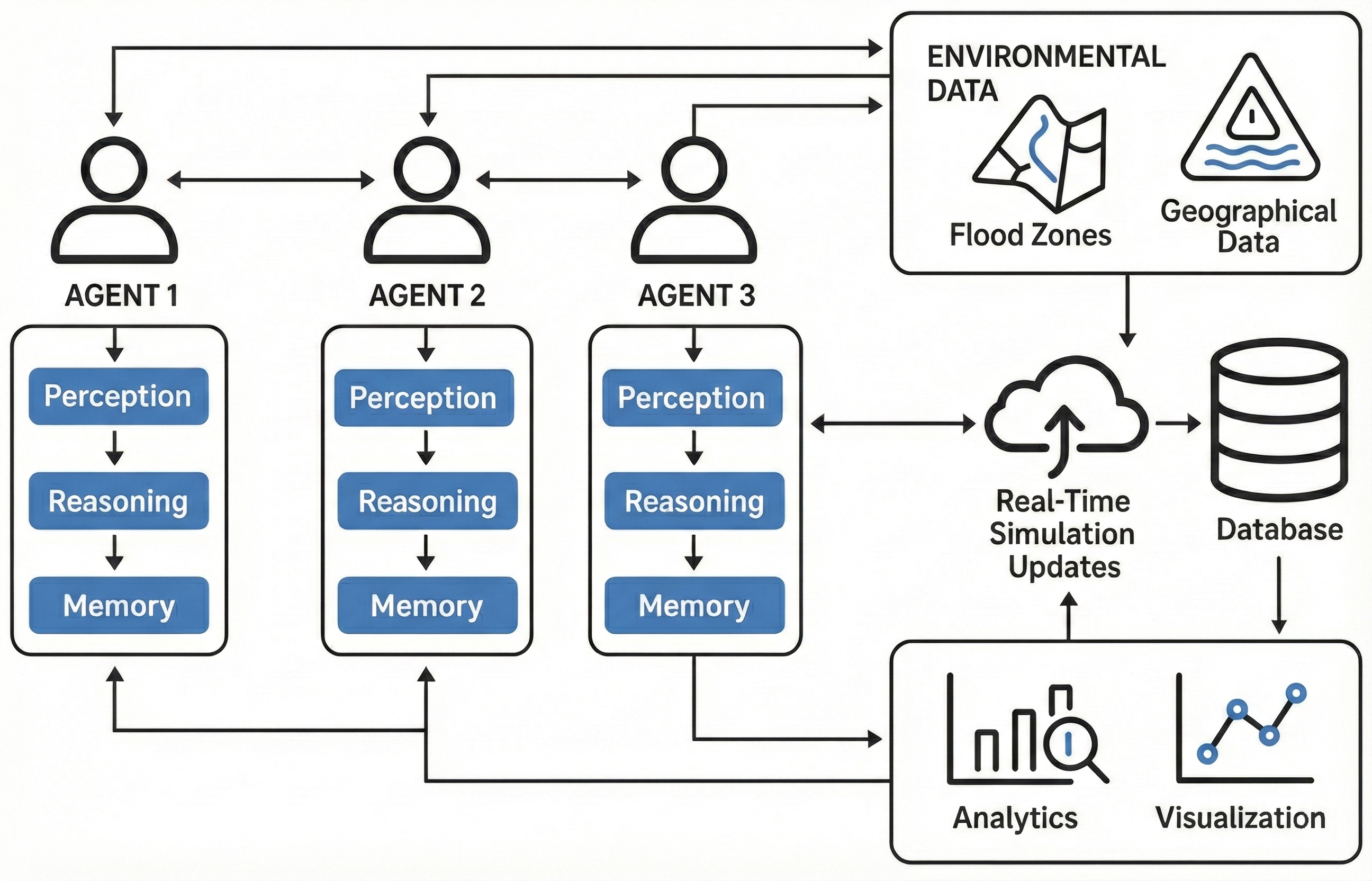}
    \caption{RESPOND architecture: interacting agents enhanced by LLMs and real-time flood data, produce population-scale simulations and predictions}
    \label{fig:placeholder}
    \vspace{-5mm}
\end{figure}

\section{System Description}
RESPOND is a modular platform that simulates the interaction between floods dynamics and human responses through three core modules.

\paragraph{Flood forecasting and mapping module} generates high-resolution flood-depth maps as the main environmental input. It combines real-time meteorological, river gauge, and topographic data with hydrological and machine learning models \cite{mitrovic2023data} to simulate water flow and inundation~\cite{OkeukwuOgbonnaya2025_llm_surveys_arxiv}. The maps are continuously updated, refined with multimodal models that integrate visual data~\cite{Lyu2025_wrr_flood_depth}, and organized within a geospatial information framework for spatial reasoning.

\paragraph{Multi-agent simulation module} represents individuals as agents, each with unique attributes, goals, and decision-making processes. Agents sense their environment, including local flood depths, and interact through a simulated communication network.

\paragraph{LLM-enhanced agent cognition module} equips agents with advanced reasoning capabilities using LLMs. Unlike rule-based systems, LLMs let agents interpret unstructured inputs such as road-closure reports, social media updates, or official alerts. Agents can reason about risks, evaluate evacuation routes, adjust priorities (e.g., family safety over property protection), and communicate in natural language. This creates more realistic simulations of evacuation, resource seeking, and information sharing~\cite{Gao2024_nature_abms,Chen2025_hai_simulating_agents,Grobelnik2025_emergent_sikdd}.

Together, these modules create a powerful simulation where real-time environmental dynamics directly shape adaptive, human-like population behaviors. RESPOND provides new insights into how collective responses emerge during disasters, helping researchers and practitioners better prepare for and manage crises.

\begin{figure}
    \centering
    \includegraphics[width=1\linewidth]{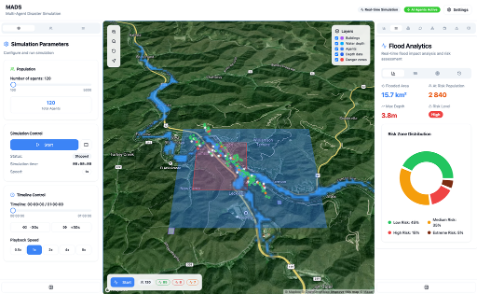}
    \caption{RESPOND user interface, simultaneously demonstrating agents behavior and natural disaster impact.}
    \label{fig:10}
    \vspace{-5mm}
\end{figure}

\section{Discussion and Conclusion}

Our platform substantially advances disaster preparedness by integrating dynamic environmental models with realistic human behavior. Unlike traditional simulators, it establishes a continuous feedback loop between flood forecasting, multi-agent simulation, and LLM-driven cognition, enabling adaptive responses to evolving threats~\cite{Delrieu2021_applsci_prob_flood,Gao2024_nature_abms}. This interplay is critical for understanding cascading disaster effects.  

LLM-enhanced cognition allow agents to interpret unstructured information, reason in context, and adapt decisions beyond fixed rules~\cite{Gao2024_nature_abms,Chen2025_hai_simulating_agents,Grobelnik2025_emergent_sikdd}. This allows exploration of scenarios with ambiguity and social dynamics that simpler models cannot capture ~\cite{Piao2025_agentsociety_arxiv,Zhang2025_social_science_arxiv}.  

RESPOND delivers actionable insights for emergency managers, urban planners, and policymakers. It can improve evacuation planning, resource allocation, and communication strategies, while also supporting resilience planning and policy evaluation~\cite{Alomari2023_ijdr_saee,Ma2025_safety_science_fire_evac}.  

Future directions optimizing scalability and LLM performance, expanding multimodal data integration, and exploring human-in-the-loop simulation~\cite{Lyu2025_wrr_flood_depth,Chen2024_sensors_multimodal_disasters,Zhu2024_ijgis_flood_llm}. Thanks to its modular design, RESPOND can also be extended to other disaster types.

\par\smallskip
\noindent\begin{minipage}{\columnwidth}
\textbf{Publication note}\quad
This author version corresponds to the AAAI 2026 Demonstration Track paper published in \emph{Proceedings of the AAAI Conference on Artificial Intelligence} \textbf{40}(48), 41694--41696 (2026). DOI: \url{10.1609/aaai.v40i48.42384}.\par
\end{minipage}\par

\bibliography{aaai2026}


\end{document}